\documentclass[aps,prb,10pt,twocolumn,superscriptaddress,floatfix]{revtex4-2}

\usepackage[T1]{fontenc}
\usepackage{amsmath,amssymb}
\usepackage{graphicx}
\usepackage{booktabs}
\usepackage{xcolor}
\usepackage{listings}
\usepackage[hidelinks]{hyperref}

\newcommand{\code}[1]{\texttt{#1}}
\newcommand{\kg}{\textsc{KwantGPU}}
\newcommand{\cont}{\mathcal{C}}
\lstdefinestyle{py}{
  language=Python,
  basicstyle=\ttfamily\footnotesize,
  keywordstyle=\normalcolor,
  commentstyle=\normalcolor,
  stringstyle=\normalcolor,
  showstringspaces=false,
  columns=fullflexible,
  keepspaces=true,
  frame=lines,
  framesep=3pt,
  xleftmargin=2pt,
  aboveskip=6pt,
  belowskip=4pt,
  captionpos=b,
}
\makeatletter
\renewcommand{\subsubsection}{\@startsection{subsubsection}{3}{\z@}{1.1ex \@plus .5ex \@minus .2ex}{.7ex}{\normalfont\small\bfseries}}
\makeatother

\begin{document}

\title{KwantGPU: Drop-in GPU acceleration of Kwant for quantum-transport\texorpdfstring{\\}{ }
parameter sweeps and disorder ensembles}

\author{Jacob R. Taylor}
\author{Sankar Das Sarma}
\affiliation{Condensed Matter Theory Center and Joint Quantum Institute, Department of Physics,
University of Maryland, College Park, Maryland 20742-4111 USA}

\date{\today}

\begin{abstract}
\kg{} accelerates quantum transport calculations on GPUs while
preserving the Kwant~1.5 interface. Replacing \code{import kwant}
with \code{import kwantgpu as kwant} lets existing scripts keep
their device definitions, \code{smatrix} calls and analysis.
Parameter sweeps, disorder averages, and the generation of training
data for neural networks need many independent calculations, which we
solve together in batches.
On nine standard quantum transport devices, one NVIDIA H100 runs
batches of disordered devices more than $1{,}000$ times faster
in double precision than stock Kwant on one CPU core, and up to
$150{,}000$ times faster for $65{,}536$ 100-site wires.
Even sweeps of a single device are $90$--$550$
times faster, including the lead calculation.
Generating $512$ conductance maps of disordered Majorana
nanowires takes $2.9$~s on the H100 and $2.8$~hours on one CPU core.
The chain and quadtree solvers eliminate the device interior
in slices for wires and in tiles for planar devices. The general solver
uses cuDSS for sparse factorization, with an estimated speedup of up to
$420$ for batches of cubes with $32^3$ sites.
The double-precision transmissions typically agree with
Kwant to a few $10^{-12}$ or better.
\end{abstract}

\maketitle

\section{Introduction}
\label{sec:intro}

\begin{figure}[t]
 \centering
 \includegraphics[width=\columnwidth]{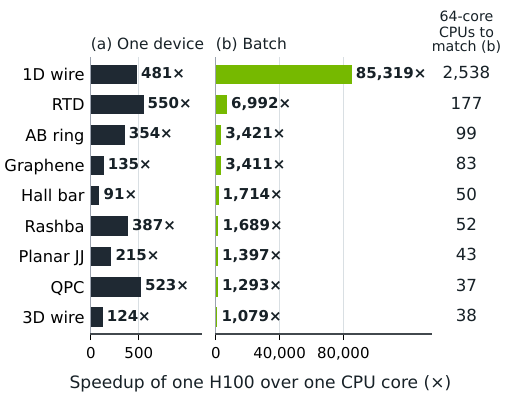}
 \caption{Speedup of one H100 over stock Kwant on one CPU core for
 nine devices (Table~\ref{tab:devices}), in double precision. (a)~Sweep of one
 device including the lead calculation. (b)~Batch of disordered devices, on a different scale. Right column:
 64-core CPUs needed to match one H100 in (b). A 1D wire with only $100$
 sites reaches about $150{,}000\times$. RTD: double barrier; AB: Aharonov--Bohm; QPC:
 point contact; JJ: Josephson junction.}
 \label{fig:devices}
\end{figure}

\begin{figure*}[t]
 \centering
 \includegraphics[width=0.85\textwidth]{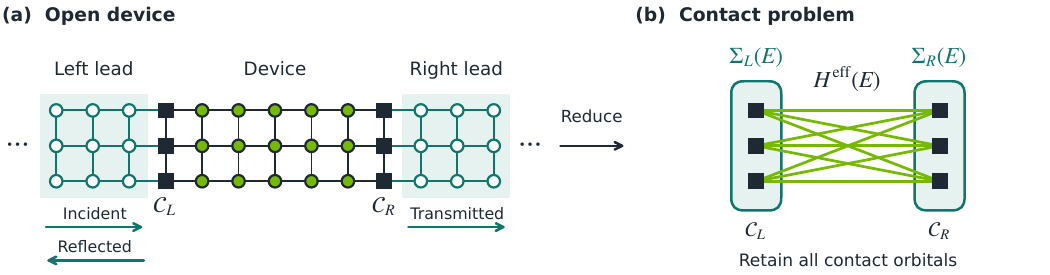}
 \caption{(a)~An incident wave can return to the left lead or enter the right lead.
 Dark squares mark the device contacts, $\cont_L$ and $\cont_R$. The reduction removes the green sites.
 (b)~Each lead then contributes a self-energy $\Sigma_l$ (teal), and the effective device Hamiltonian
 $H^{\rm eff}$ couples the contacts (green). Only hoppings between opposite contacts are shown.}
 \label{fig:open}
\end{figure*}

Kwant~\cite{Groth2014} has made quantum transport simulations easy to
set up. A short Python script defines a tight-binding model of any shape and
attaches its leads. Kwant then calculates the scattering matrix, which gives
the conductance through the Landauer--B\"uttiker
formalism~\cite{Landauer1957,Buttiker1985,Buttiker1986,Datta1995}.

Kwant solves one scattering problem at a time. Every energy, gate voltage and
disorder realization~\cite{Beenakker1997} needs a new calculation, which takes
about $0.1$~s on a CPU core for a device with a few thousand orbitals
(Table~\ref{tab:devices}). This is fast enough for a single conductance curve,
but a map of $100\times100$ points for $100$ disorder realizations takes more
than a day. Simulations of this size are needed, for example, to distinguish
Majorana zero modes from the effects of disorder in
nanowires~\cite{DasSarma2021,Aghaee2023} and to train neural networks that
infer disorder~\cite{Taylor2024} or topological indicators~\cite{TaylorDasSarma2025}
from conductance maps.

Here we introduce \kg{}, which runs these calculations on a graphics processing
unit (GPU) up to $150{,}000\times$ faster than Kwant on one CPU core. \kg{} is
backward compatible with Kwant and can be used by adding only a few lines of
code to an existing Kwant script. Changing the import line is enough to run the
script, and one more call solves thousands of devices at once. The
transmissions typically agree with Kwant to a few $10^{-12}$ or better
(Sec.~\ref{sec:precision} and Supplemental Material).

We tested nine standard quantum transport devices: a quantum point contact, a
double barrier, an Aharonov--Bohm ring, a graphene ribbon, a Rashba strip, a
Hall bar, a planar Josephson junction, and Majorana wires in one and three
dimensions. Depending on the device,
we solved hundreds to tens of thousands of different disorder realizations at
once. On an NVIDIA H100, all nine then run more than $1{,}000\times$ faster,
and a 1D wire with $300$ sites runs about $85{,}000\times$ faster
(Fig.~\ref{fig:devices}). The peak of about $150{,}000\times$ belongs to a 100-site
wire. To match one H100 on the 300-site
wire, one would need about $2{,}500$ 64-core workstations running Kwant, or
about $160{,}000$ CPU cores. A million disordered 300-site wires
take $0.27$~s, and a million 3D wires, the slowest of the nine, about two
minutes. Computing $512$ conductance maps of disordered Majorana
nanowires takes $2.9$~s instead of $2.8$~h on one core
(Sec.~\ref{sec:ninedev}). Disorder studies that used to run overnight can
therefore be explored interactively.

This speed comes from solving many devices together. Earlier GPU programs for
quantum transport speed up one large system, such as a wide graphene
ribbon~\cite{Ihnatsenka2012}, a tight-binding system with millions of sites~\cite{Fan2018}
or a nanostructure described from first principles~\cite{Calderara2015}.
MUMPS~\cite{Amestoy2001}, the sparse solver inside Kwant, can now also use a
GPU~\cite{MUMPSguide}. For our nine devices, \kg{} is still three to nearly five orders of
magnitude faster than Kwant, even with the GPU version of MUMPS utilized
(Sec.~\ref{sec:ninedev}). MUMPS sends only its largest matrix blocks to the GPU,
and the blocks of the nine devices are all too small.

Within this work, we develop GPU solvers and custom CUDA kernels that calculate
many devices at once. The calculations of a study are independent and share the
same hopping pattern, so we plan the work once and solve them as a \emph{batch}.
We also reduce the work for each device. Only the orbitals that touch the leads
enter the scattering matrix, so we first remove the interior. This is the
contraction of a tensor network~\cite{Orus2014}, which we do in slices for a wire
and in tiles for a planar device. The custom kernels do this for the small
blocks of narrow devices, where standard GPU libraries are slow.
Three-dimensional and irregular devices use a general sparse solver.\looseness=-1

\subsection{Using KwantGPU from a Kwant script}
\label{sec:api}

An existing Kwant script can use \kg{} by replacing \code{import kwant}
with \code{import kwantgpu as kwant}.
Listing~\ref{lst:dropin} shows the change for a finalized device
\code{fsys} with a gate voltage \code{V0}.

\noindent\begin{minipage}{\columnwidth}
\begin{lstlisting}[captionpos=t,caption={An existing Kwant
calculation, with the import changed.},label=lst:dropin]
import kwantgpu as kwant  # was: import kwant

p = dict(V0=0.2)
S = kwant.smatrix(fsys, 0.5, params=p)
t = S.submatrix(1, 0)     # from lead 0 to lead 1
T = S.transmission(1, 0)  # sum of |t|^2
\end{lstlisting}
\end{minipage}

At one energy, \code{smatrix} returns a Kwant \code{SMatrix}.
Its \mbox{\code{submatrix(a, b)}} gives amplitudes from lead
\code{b} to lead \code{a}.

Kwant needs a loop to repeat this calculation for many energies or gate
voltages. \kg{} replaces the loop with a \code{Scan}, which prepares the device
once and then parallelizes over both the energy and the device parameters, such
as gate voltages, magnetic fields or superconducting phases. We pass the energies as
a NumPy array or the parameter choices as a list, and the GPU solves all of them at
the same time. Each entry of the list is a complete set of parameters, so several
parameters can change from one entry to the next, and each entry can have its own
energy.
Listing~\ref{lst:scan} scans the energy and the gate voltage.
\begin{lstlisting}[captionpos=t,caption={A scan of the energy
and of a device parameter.},label=lst:scan]
import numpy as np
scan = kwant.Scan(fsys, compile=True)

# 32 energies in parallel
E = np.linspace(0.1, 1.0, 32)
S = scan(E, params=p)     # 32 scattering matrices

# 101 gate voltages in parallel
V = np.linspace(0, 1, 101)
T = scan.transmissions(
    0.5, params=[dict(V0=v) for v in V])
G = T[:, 1, 0]            # one value per voltage
\end{lstlisting}
With \code{compile=True}, \code{Scan} translates the NumPy expressions in
the callbacks, such as a gate potential containing \code{np.exp}, and evaluates
them for all voltages together. It no longer calls Python for every site and
voltage.

The same \code{Scan} can also solve many different devices at once. In
Listing~\ref{lst:batch} the devices share the lattice and leads of \code{fsys} but
each has its own disorder. We store it in a NumPy array \code{dV} with one row per
device and one column per site.
\noindent\begin{minipage}{\columnwidth}
\begin{lstlisting}[captionpos=t,caption={A batch of 4,096 disordered devices.},label=lst:batch]
N = len(fsys.sites)
dV = np.random.uniform(-0.5, 0.5, (4096, N))

# One energy, T has the shape (4096, 2, 2)
T = scan.batch_devices(
    0.5, params=p, onsite_deltas=dV)
G = T[:, 1, 0].mean()     # disorder average

# 32 energies each, shape (4096, 32, 2, 2)
T = scan.batch_devices(
    E, params=p, onsite_deltas=dV)

# A different gate voltage for each device
V0 = np.random.uniform(0, 1, 4096)
T = scan.batch_devices(
    0.5, device_params=dict(V0=V0),
    onsite_deltas=dV)
\end{lstlisting}
\end{minipage}

The second call solves every device at every energy in \code{E}.
Use \code{params} for values shared by all devices and
\code{device\_params} for values that vary between them. A device can
also receive an array, for example one random hopping per bond.

A batch can sweep a list of parameter choices just as it sweeps
energies. \code{Scan} splits the batch when it exceeds GPU memory and
accepts arrays already on the GPU. The output axes are device, energy
or parameter choice, outgoing lead, and incoming lead.

On the GPU, an ordinary \code{smatrix} call uses cuDSS.
Small systems can run on the CPU. For repeated calculations,
\code{Scan} selects the solver automatically
(Table~\ref{tab:engines}).

\begin{table}[htb]
\caption{Typical GPU solvers for $N$ orbitals with short-range
hopping. Work estimates assume a cube, $L$ slices of $w$ orbitals
or a compact planar device, respectively.}
\label{tab:engines}
\begin{ruledtabular}
\setlength{\tabcolsep}{2pt}
\begin{tabular}{llll}
Solver & Device & Algorithm & Work \\
\colrule
cuDSS & 3D or irregular & Sparse LU & $O(N^2)$ \\
\code{chain} & Narrow strip & Cyclic reduction & $O(Lw^3)$ \\
\code{quadtree} & Wide 2D strip & Nested dissection & $O(N^{3/2})$ \\
\end{tabular}
\end{ruledtabular}
\end{table}

For transmission sweeps and disorder batches, \code{Scan}
tries \code{quadtree} first on large planar devices with
disjoint contacts. Otherwise, a long sequence of narrow
slices favors \code{chain}. We use cuDSS for large batches
with a few wide slices or if neither reduction applies.

For amplitudes in Kwant's basis, \code{Scan} uses
\code{chain} or a sparse solve. Local gate sweeps can reuse the
reduction outside the gated region. The Supplemental
Material gives the routing rules.

\section{Scattering in Kwant}
\label{sec:kwant}

\begingroup
\setlength{\abovedisplayskip}{5pt plus 1pt minus 1pt}
\setlength{\belowdisplayskip}{5pt plus 1pt minus 1pt}

In Fig.~\ref{fig:open}(a), $H_S$ describes the device and
$H_L$ one cell of a periodic lead~\cite{Groth2014}. The hopping
$V_{LS}$ takes a wave from the device into the first lead cell
and $V_L$ takes it one cell farther. Their conjugate transposes
($\dagger$) take it back. The full Hamiltonian is
\begin{equation}
 H_{\rm tot}=
 \begin{pmatrix}
 H_S & V_{LS}^\dagger & 0 & \cdots \\
 V_{LS} & H_L & V_L^\dagger & \cdots \\
 0 & V_L & H_L & \ddots \\
 \vdots & \vdots & \ddots & \ddots
 \end{pmatrix}.
 \label{eq:ham}
\end{equation}
For several leads, $H_L$ and $V_L$ have one block per lead
on the diagonal. We stack the couplings in $V_{LS}$.

The wave function $\Psi$ at energy $E$ satisfies
$H_{\rm tot}\Psi=E\Psi$. We write $\psi$ for its device
part and $I$ for the identity.

On the $n$th lead cell, counting from $n=1$, a mode is
$\lambda^n\chi$, with profile $\chi$ and Bloch factor $\lambda$.
Substitution in an interior lead row of Eq.~\eqref{eq:ham} gives
\[
 \big[V_L+\lambda(H_L-EI)+\lambda^2 V_L^\dagger\big]\chi=0 .
\]
Kwant solves an equivalent linear eigenproblem for each
lead on the CPU by an ordinary or generalized Schur
decomposition. The eigenvalues give $1/\lambda$. For
propagating modes ($|\lambda|=1$), or channels, Kwant recovers $\chi$
from the eigenvectors and normalizes it to unit current.

Incoming modes carry current toward the device and outgoing
modes carry it away. Evanescent modes with $|\lambda|<1$
decay along the lead.

For $r$ modes we collect the profiles and step factors in
\[
 U=\underbrace{[\chi_1\ \cdots\ \chi_r]}_{\text{one column per mode}},
 \qquad
 \Lambda=\underbrace{\mathrm{diag}(\lambda_1,\ldots,\lambda_r)}_{\text{same mode order}} .
\]
Column $j$ of $U\Lambda$ is $\lambda_j\chi_j$.
We group incoming modes in $U_{\rm in},\Lambda_{\rm in}$
and outgoing and decaying modes in $U_{\rm out},\Lambda_{\rm out}$.
For stability Kwant represents decaying modes by Schur vectors.

Given the vector $\mathbf a$ of incoming amplitudes, we
seek $\psi$ and the vector $q$ of outgoing and decaying
amplitudes. Extending the lead back onto the contact gives
$U_{\rm in}\mathbf a+U_{\rm out}q$. Advancing one cell gives
the wave function on the first lead cell,
\[
 \psi_{\rm first}=
 \underbrace{U_{\rm in}\Lambda_{\rm in}\mathbf a}_{\text{incident}}
 +\underbrace{U_{\rm out}\Lambda_{\rm out}q}_{\text{outgoing and decaying}} .
\]
The device row of Eq.~\eqref{eq:ham} requires
\[
 (H_S-EI)\psi+V_{LS}^\dagger\psi_{\rm first}=0 .
\]
In the first lead cell, hopping from the device must give
the same contribution as hopping from the extended lead,
\[
 V_{LS}\psi=V_L(U_{\rm in}\mathbf a+U_{\rm out}q).
\]
Substituting $\psi_{\rm first}$ and moving the incident
terms to the right gives the wave function matching equation,
\begin{widetext}
\begin{equation}
 \scalebox{1.22}{$\displaystyle
 \underbrace{\begin{pmatrix}
 H_S-EI & V_{LS}^\dagger U_{\rm out}\Lambda_{\rm out} \\[4pt]
 V_{LS} & -V_L U_{\rm out}
 \end{pmatrix}}_{\text{device and first lead cells}}
 \underbrace{\begin{pmatrix}\psi\\[4pt]q\end{pmatrix}}_{\text{unknowns}}
 =
 \underbrace{\begin{pmatrix}
 -V_{LS}^\dagger U_{\rm in}\Lambda_{\rm in} \\[4pt]
 V_L U_{\rm in}
 \end{pmatrix}\mathbf a}_{\text{incident wave}} . $}
 \label{eq:match}
\end{equation}
\end{widetext}

The scattering matrix $S$ maps the incoming amplitudes
to the propagating part of $q$,
\begin{equation}
 q_{\rm prop}=S\mathbf a .
 \label{eq:smatrix}
\end{equation}
\noindent\begin{minipage}{\columnwidth}
Kwant solves Eq.~\eqref{eq:match} with MUMPS~\cite{Amestoy2001}
when available. One factorization serves all incident
channels. Unit incidence in channel $m$ gives column
$m$ of $S$.
\end{minipage}

\endgroup
\section{GPU solvers}
\label{sec:engines}

At one energy, changing the incident channel changes only
the right-hand side of Eq.~\eqref{eq:match}. The 32 energies in
Listing~\ref{lst:scan} require 32 different matrices, as would 32
gate voltages or disorder realizations. Solving them one
after another wastes most of the GPU. For the small devices of
Sec.~\ref{sec:batch}, an H100 is only $3.7$--$11.3$ times faster than one
CPU core on a single device, but $1{,}771$--$5{,}355$ times faster when
it solves 512 of them together.

\begin{figure*}[t]
 \centering
 \includegraphics[width=0.96\textwidth]{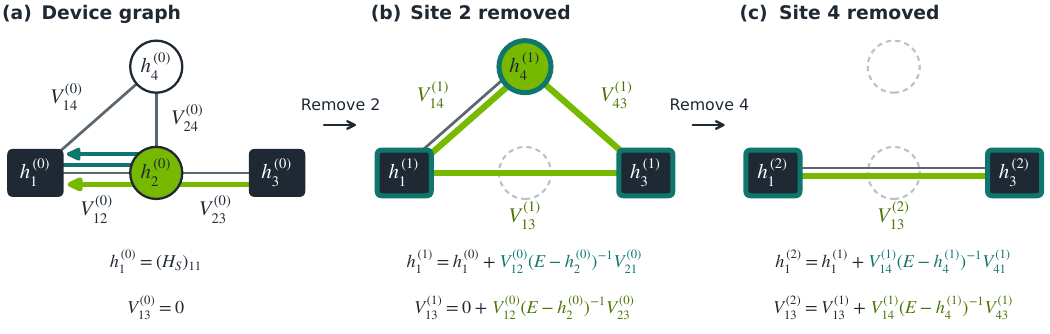}
 \caption{Removing the interior sites one at a time. Dark squares mark contacts and
 the green site is removed next. (a)~A path through site 2 either returns to the site
 it came from (teal arrows) or connects two neighbors (green arrow). (b)~The returning
 paths correct the on-site block of every neighbor (teal outlines). The other paths create
 two new edges (green) and add to the existing edge between 1 and 4 (gray and green).
 (c)~Removing site 4 in the same way leaves only the contacts. The equations follow
 $h_1$ and $V_{13}$ through both steps. Superscripts count steps, and each edge
 represents hopping in both directions.}
 \label{fig:reduction}
\end{figure*}

We can solve them together because they differ only in their numbers.
A new energy, gate voltage or disorder potential changes the values in the
matrix, but not which orbitals of the device are connected. We therefore
plan the order of the calculation once and carry out each step for the
whole batch at the same time. Our three solvers differ in how they
order the calculation, and \kg{} selects one according to device
geometry, size and the requested observable (Table~\ref{tab:engines}).

\subsection{General geometries (cuDSS)}
\label{sec:cudss}

Kwant can treat any geometry because it solves
Eq.~\eqref{eq:match} with a general sparse solver. We first
keep this approach and replace MUMPS with cuDSS~\cite{cuDSSlib},
NVIDIA's sparse direct solver for GPUs. Kwant computes
the lead modes and assembles Eq.~\eqref{eq:match} on the
CPU. At one energy, cuDSS uses sparse LU factorization to
solve for $\psi$ and $q$ together. For an energy vector,
\code{smatrix} queues one such solve per energy.

With \code{Scan}, cuDSS can solve the whole batch together, but
only if all matrices share the same pattern of stored entries.
The lead modes vary with energy, but the orbitals coupled
to each lead stay fixed. We therefore eliminate the lead
amplitudes $q$ and keep only their effect on these orbitals.
This leaves one equation for the device wave function.

For incidence in channel $m$, let $\psi_m$ be the device
wave function. Using the same Kwant lead modes, we solve
the lower row of Eq.~\eqref{eq:match} for $q$ in terms of
$\psi_m$. Substitution into the upper row gives a source
$s_m$ for the incident wave and a self-energy $\Sigma_l$
for propagation into lead $l$ and back. Multiplying by
$-1$ gives
\begin{equation}
 \left[EI-H_S-\sum_l\Sigma_l(E)\right]\psi_m=s_m .
 \label{eq:device}
\end{equation}
In terms of the modes in Eq.~\eqref{eq:match}, these are
\begin{align*}
 \sum_l\Sigma_l&=V_{LS}^\dagger U_{\rm out}\Lambda_{\rm out}
 (V_LU_{\rm out})^{-1}V_{LS},\\
 s_m&=V_{LS}^\dagger\big[U_{\rm in}\Lambda_{\rm in}\\
 &\quad-U_{\rm out}\Lambda_{\rm out}(V_LU_{\rm out})^{-1}
 V_LU_{\rm in}\big]e_m ,
\end{align*}
where $e_m$ has a 1 in channel $m$ and zeros elsewhere. The
Supplemental Material gives the derivation and treats the case
where $V_LU_{\rm out}$ cannot be inverted.

Each $\Sigma_l$ acts only on the contact orbitals of lead
$l$. By storing the full contact block at every energy we
give cuDSS a single pattern to analyze. It then factors
each matrix and solves Eq.~\eqref{eq:device} for $\psi_m$.
We recover $q$ from the lower row of Eq.~\eqref{eq:match}.

Batched cuDSS on an H100 is up to $324$ times
faster than the estimated time for stock Kwant on one CPU core
for sweeps of $101$ energies, and up to $421$ times faster for batches of
disordered devices (Sec.~\ref{sec:size}).

\subsection{General graph reduction}
\label{sec:graph}

cuDSS solves Eq.~\eqref{eq:device} for the wave function everywhere
in the device, but we use very little of it. The lower row of
Eq.~\eqref{eq:match} contains $\psi$ only through $V_{LS}\psi$, so the
scattering matrix depends only on the wave function at the contacts,
where the device touches the leads. For example, in a planar device
of $100{,}352$ sites, only $448$ touch the leads.

We would therefore like to remove the interior and solve only for the
contacts. Electrons still cross the interior, so whenever we remove
a site we must add the paths through it to the Hamiltonian of its
neighbors. Once only the contacts are left, we have a much smaller problem
with the same scattering matrix. Both \code{chain} and
\code{quadtree} work this way. All members of a batch have the same
connections, so the GPU can remove the same sites from all of them at once.

To keep track of the paths, we draw the device as a graph
[Fig.~\ref{fig:reduction}(a)]. Each node $i$ represents a
group of orbitals, such as one site, and an edge joins two nodes
if electrons can hop between them. The blocks of $H_S$ give
the starting values,
\[
 h_i^{(0)}=\underbrace{(H_S)_{ii}}_{\text{within group }i},\qquad
 V_{ij}^{(0)}=\underbrace{(H_S)_{ij}}_{\text{hopping from }j\text{ to }i} .
\]
For a Hermitian Hamiltonian, $V_{ji}=V_{ij}^\dagger$. The superscript
counts reduction steps, and we omit it when describing a single step.

We keep every contact and remove the other nodes one at a time.
Choose a node $k$ that touches no lead and write $\psi_k$ for its
wave function. Its row of Eq.~\eqref{eq:device} contains no source
and no self-energy, leaving
$(E-h_k)\psi_k=\sum_j V_{kj}\psi_j$, where $j$ runs over
the neighbors of $k$. If $E-h_k$ is invertible, then
\begin{equation}
 \psi_k=(E-h_k)^{-1}\sum_{j}V_{kj}\psi_j .
 \label{eq:node}
\end{equation}
We substitute Eq.~\eqref{eq:node} into $V_{ik}\psi_k$ at each
neighbor $i$. Propagation from $i$ to $k$ and back changes $h_i$.
Propagation from $j$ through $k$ to $i$ changes $V_{ij}$. Thus
\begin{subequations}\label{eq:graph}
\begin{align}
 h_i &\leftarrow h_i+\underbrace{V_{ik}(E-h_k)^{-1}V_{ki}}_{i\ \to\ k\ \to\ i},
 \label{eq:graphnode}\\
 V_{ij}&\leftarrow V_{ij}+\underbrace{V_{ik}(E-h_k)^{-1}V_{kj}}_{j\ \to\ k\ \to\ i},
 \quad i\ne j .
 \label{eq:graphedge}
\end{align}
\end{subequations}

Apply Eq.~\eqref{eq:graphnode} to every neighbor and
Eq.~\eqref{eq:graphedge} to every distinct pair of neighbors,
using the blocks at the start of the step. Then delete $k$ and
its edges. In Fig.~\ref{fig:reduction}(a)
there is no direct hopping between 1 and 3, so $V_{13}$ starts at
zero. Sites 1 and 4 already share a bond. Their two amplitudes add
and can interfere. The next step uses the updated nodes and edges
in Fig.~\ref{fig:reduction}(b) to obtain Fig.~\ref{fig:reduction}(c).

This elimination forms a Schur complement~\cite{MacKinnon1985}.
Recursive Green's-function and knitting methods use related
eliminations~\cite{LeeFisherLocalization1981,Kazymyrenko2008}.
We compute $(E-h_k)^{-1}V_{kj}$ by an LU solve. The GPU
can eliminate nodes in parallel if no edge joins them.
At each shared neighbor we add all the corrections.

The reduction is also the exact contraction of a tensor
network~\cite{Orus2014}. Each node is a tensor and each edge a bond between two
tensors. Removing node $k$ contracts its bonds and leaves new ones between its
neighbors. The electrons do not interact, so the tensors are
Gaussian~\cite{Kraus2010}, and the blocks $h_i$ and $V_{ij}$ describe them without
truncation. The order of the contractions decides the cost~\cite{Markov2008},
but not the result. \code{chain} and \code{quadtree} are two such orders, for
narrow and for wide devices.

\kg{} is written in Python and runs these steps on the GPU with
CuPy~\cite{Okuta2017}. For large blocks it calls NVIDIA's cuBLAS library, which
does each solve and each multiplication separately. This is inefficient for
blocks of only a few orbitals, so for these we wrote our own CUDA kernels. One
kernel reads the blocks around node $k$, applies Eq.~\eqref{eq:graph} and
writes the updated blocks. It does this at once for all nodes removed in the
step and all devices in the batch.

\begin{figure*}[t]
 \centering
 \includegraphics[width=\textwidth]{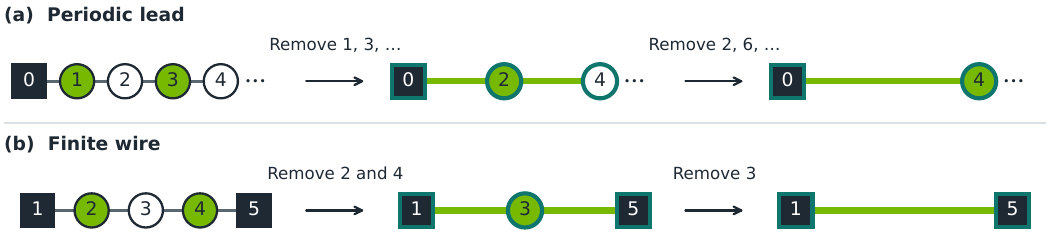}
 \caption{Equation~\eqref{eq:graph} for a lead and a wire. Read each row from
 left to right. Dark squares are kept throughout, and green nodes are
 removed in the next step. Green lines are new edges and teal outlines mark
 corrected blocks, as in Fig.~\ref{fig:reduction}.
 (a)~In a semi-infinite lead the distance from the surface cell 0
 to its next neighbor doubles at each step. The chain continues
 beyond the cells shown. (b)~In a finite wire the two contact slices
 remain after two rounds.}
 \label{fig:orders}
\end{figure*}

\begin{figure*}[t]
 \centering
 \includegraphics[width=\textwidth]{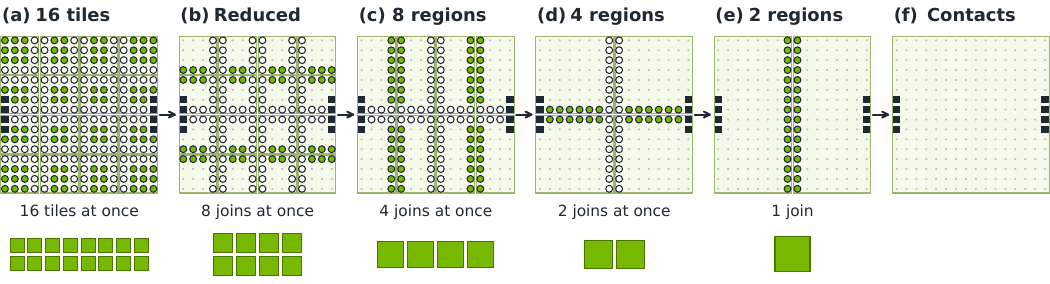}
 \caption{Equation~\eqref{eq:graph} for a planar device with nearest-neighbor
 hopping. Green sites are removed in the next step. Open circles still touch
 another region, dark squares are contacts, and pale dots are sites already
 removed. (a)~The interiors of all tiles are removed at once. (b)--(e)~In
 each round we join pairs of regions and remove the sites along their shared
 edge. (f)~Only the contacts remain. The squares below show the matrices
 handled in each step, with sides proportional to the size of the largest.
 We omit the effective hoppings.}
 \label{fig:tiles}
\end{figure*}

In Figs.~\ref{fig:orders} and \ref{fig:tiles} we apply
Eq.~\eqref{eq:graph} to lead cells, wire slices and planar tiles.

\subsection{Reducing a semi-infinite lead}
\label{sec:leads}

The self-energies in Sec.~\ref{sec:cudss} come from Kwant's lead
modes, which take a Schur decomposition on the CPU for every lead and
energy. For transmission, \code{chain} and \code{quadtree} need only
$\Sigma_l$. We would therefore like to skip the modes and remove the
lead cells directly, as we did for the device sites.

A lead has infinitely many cells, so we cannot remove them one at a
time. But they are all identical, so we can remove every second cell
at once. This leaves a chain of the same form with twice the spacing,
and we repeat the step until only the surface cell matters. This is
Sancho--Rubio doubling~\cite{Sancho1985}. All disordered copies of a
device have the same leads, so at a fixed energy we reduce each lead
once for the whole batch.

Section~\ref{sec:graph} already gives the rule for removing a node, so
we only need to say what the nodes are and which ones we remove. In
Fig.~\ref{fig:orders}(a) each node is one lead cell. Cell 0 touches the
device ($n=1$ in Sec.~\ref{sec:kwant}). Using $H_L$ and $V_L$ for the
blocks of this lead, the starting values are
\[
 h_i^{(0)}=H_L,\qquad
 V_{i+1,i}^{(0)}=V_L,\qquad
 V_{i,i+1}^{(0)}=V_L^\dagger .
\]
No edge joins two odd cells, so we can remove all of them together.
Cell 1 has two neighbors, 0 and 2. Setting $k=1$,
Eq.~\eqref{eq:graphnode} adds the path from 0 to 1 and back, and
Eq.~\eqref{eq:graphedge} creates an edge between 0 and 2,
\begin{align}
 h_0^{(1)} &= H_L+\underbrace{V_L^\dagger(E-H_L)^{-1}V_L}_{0\ \to\ 1\ \to\ 0},\nonumber\\
 V_{02}^{(1)} &= \underbrace{V_L^\dagger(E-H_L)^{-1}V_L^\dagger}_{2\ \to\ 1\ \to\ 0} .
 \label{eq:leadstep}
\end{align}
Each of the other remaining cells loses a neighbor on both sides, so
Eq.~\eqref{eq:graphnode} corrects it twice. These cells are again
identical, and we repeat the step with the updated blocks. The next
step removes cells $2,6,\ldots$ and connects 0 to 4.

At a real energy a propagating wave never decays, so cell 0 would
always stay connected to the rest of the lead. We therefore replace
$E$ by $E+i\eta$ in every step, with a small $\eta>0$. This selects the
outgoing waves and makes them decay, so the edge from cell 0 vanishes
as the spacing grows. Cell 0 is then left alone with the
Hamiltonian $h_0^{(\infty)}$, and its only neighbor is the device.
We remove it with Eq.~\eqref{eq:graphnode} as well. The correction to
the device is the self-energy of lead $l$,
\begin{equation}
 \Sigma_l(E)=\lim_{\eta\to0^+}
 \underbrace{V_{lS}^\dagger\big[E+i\eta-h_0^{(\infty)}\big]^{-1}V_{lS}}_
 {\text{device}\ \to\ \text{cell 0}\ \to\ \text{device}} ,
 \label{eq:sigma}
\end{equation}
where $V_{lS}$ is the block of $V_{LS}$ coupling the device to
lead $l$. This is the same $\Sigma_l$ that enters Eq.~\eqref{eq:device}.

We use doubling for small blocks that mix orbitals, as in the Majorana
wire of Sec.~\ref{sec:ninedev}. If the hopping is proportional to the
identity, diagonalizing $H_L$ gives independent scalar channels
instead. The Supplemental Material covers larger blocks and the
fallback to Kwant's modes.

\subsection{Wires and narrow strips (chain)}
\label{sec:chain}

A wire is long but narrow. The natural order is to remove its slices
one after another, from one end to the other. Each step is then a small
calculation that must wait for the one before it, which gives the GPU
little to do in parallel. We would like to remove many slices at once,
but two neighboring slices change each other. We therefore
remove every second slice, as we did for the lead cells. This leaves
the same two ends, but a wire of $1{,}000$ slices takes $10$ rounds
instead of nearly $1{,}000$ steps.

Each node is now one slice, coupled only to the slices next to
it~\cite{Wimmer2009}. The blocks of $H_S$ again give the starting
values, and we keep the two end slices, where the leads attach. In
Fig.~\ref{fig:orders}(b) we first remove slices 2 and 4 together.
Slice 3 loses a neighbor on both sides, so Eq.~\eqref{eq:graphnode}
corrects it twice, and slices 1 and 5 once.
Eq.~\eqref{eq:graphedge} connects 3 to both ends. We then
remove slice 3 with its updated blocks, which connects 1 to 5. This
order is known as cyclic reduction~\cite{Buzbee1970}.

Unlike the lead cells, the slices can all differ, because each has its
own gate potential and disorder. Each slice needs its own update, but
the operation is the same, so the GPU does it for all slices of a
round and all members of the batch at once.

For wide slices, as in a three-dimensional wire, cyclic reduction has a cost:
the original hoppings between slices are sparse, but the new ones from
Eq.~\eqref{eq:graphedge} are dense, so most rounds multiply dense matrices.
For a single device or small batch, eliminating slices in parallel is still
worth this extra work to keep the GPU busy. For a large batch, however, the
batch itself fills the GPU, so minimizing total arithmetic matters more than
fewer rounds. For large batches of wide two-lead devices, \code{chain}
therefore peels slices one by one from both ends toward the middle. We first
add each lead's self-energy to its end slice, so that the end slices can be
removed too. Each slice then has only one remaining neighbor, so
Eq.~\eqref{eq:graphedge} is never needed and Eq.~\eqref{eq:graphnode} uses only
the original sparse hoppings. The self-energies also broaden the slice levels,
which limits rounding errors.

\subsection{Wide planar devices (quadtree)}
\label{sec:quadtree}

A wide planar device has many orbitals per slice, so we use
nested dissection~\cite{George1973}. The FIND method also uses
nested dissection to compute selected Green's-function entries~\cite{Li2008FIND}.
We repeatedly bisect the device
along its longer side. Within each tile we eliminate the sites that
have no hoppings to other tiles. The boundary sites and contacts remain
[Fig.~\ref{fig:tiles}(a)].

We then join neighboring tiles in reverse order of the cuts
and eliminate the sites along their shared boundaries. The GPU processes
all independent joins in a round together across the batch. The last
join leaves only the contacts [Fig.~\ref{fig:tiles}(b)--(f)]. The
reduction uses the bonds of the device, so it also works with holes,
longer-range hopping and multiple leads.

\subsection{Scattering after device reduction}
\label{sec:contactsolve}

Both \code{chain} and \code{quadtree} leave an effective
Hamiltonian $H^{\rm eff}_{\cont\cont}(E)$ on the contacts $\cont$
[Fig.~\ref{fig:open}(b)]. It replaces $H_S$ in Eq.~\eqref{eq:device}.
For a fixed incident mode, restriction to the contacts gives
\begin{equation}
 \left[EI-H^{\rm eff}_{\cont\cont}(E)-\sum_l\Sigma_l(E)\right]
 \psi_{\cont}=s_{\cont}.
 \label{eq:A}
\end{equation}
The vectors $s_{\cont}$ and $\psi_{\cont}$ are the source and
wave function on the contacts. We place each $\Sigma_l$ on the
orbitals $\cont_l$ touching lead $l$. The inverse of the full
matrix in brackets in Eq.~\eqref{eq:A} is the retarded Green's
function on the contacts.

For each lead $l$, we diagonalize the broadening matrix
$\Gamma_l=i(\Sigma_l-\Sigma_l^\dagger)$ on its contact orbitals
and form $W_l$ from the orthonormal eigenvectors with positive eigenvalues,
\begin{equation}
 \Gamma_l u_j=\gamma_j u_j,\qquad
 W_l=\big[\sqrt{\gamma_j}\,u_j\big]_{\gamma_j>0}.
 \label{eq:W}
\end{equation}
The scattering matrix from lead $b$ to lead $a$ is~\cite{FisherLee1981}
\begin{widetext}
\begin{equation}
 \scalebox{1.25}{$\displaystyle
 S^{\rm surf}_{ab}=\underbrace{\delta_{ab}I}_{\text{reflection only}}
 -i\underbrace{W_a^\dagger}_{\text{project onto }a}\;
 \underbrace{\left(\left[EI-H^{\rm eff}_{\cont\cont}(E)
 -\sum_l\Sigma_l(E)\right]^{-1}\right)_{\cont_a\cont_b}}_
 {\text{propagate from contact }b\text{ to contact }a}\;
 \underbrace{W_b}_{\text{inject from }b} .
 $}
 \label{eq:surfaceS}
\end{equation}
\end{widetext}
We take the inverse over all contacts, then select rows on
$\cont_a$ and columns on $\cont_b$. The identity contributes
only for $a=b$. This is the channel basis returned by
\code{Scan.surface\_smatrix} when the leads share no contact orbitals. For Kwant's mode phases we use
the contact wave function from Eq.~\eqref{eq:A} in the
lower row of Eq.~\eqref{eq:match}.

When \code{chain} starts at the leads, it removes the contacts as well.
We then carry $W_a^\dagger$ and $W_b$ along from slice to slice, which
gives the same product in Eq.~\eqref{eq:surfaceS} without inverting
over all contacts. If the user asks for the wave function or the local density
of states inside the device, we retrace the reduction to recover them
(Supplemental Material).

\section{Precision and verification}
\label{sec:precision}

\begin{table*}[t]
\caption{The nine benchmark devices, in the order of
Fig.~\ref{fig:devices}. $w$ is the largest number of orbitals in a slice.
One curve is a sweep of a single device with the given number of
points. For the disordered copies, $t_1$ is the median time of one calculation
with stock Kwant, without device construction, the rate is the highest that
the H100 reaches, and $B$ is the number of copies per batch that fills it.
$S_{64}$ is the speedup of the 64-core CPU over one core. \code{Scan} selects
\code{quadtree} for the sweep of the QPC and for the batches of the QPC, the ring
and the Hall bar, and \code{chain} otherwise. The wires and the
Josephson junction have Bogoliubov--de Gennes Hamiltonians. The 3D wire
includes the orbital effect of the magnetic field.}
\label{tab:devices}
\begin{ruledtabular}
\begin{tabular}{llrrrrrrrr}
 & & & & \multicolumn{2}{c}{One curve} & \multicolumn{3}{c}{Disordered copies} & \\
Device & Swept quantity (points) & Orbitals & $w$ & One core (s) & H100 (ms)
 & $t_1$ (ms) & H100 (s$^{-1}$) & $B$ & $S_{64}$ \\
\colrule
1D Majorana wire & Bias (101) & 1200 & 4 & 2.6 & 5.5 & 23.0 & 3,710,000 & 32768 & 33.6 \\
Double barrier (RTD) & Energy (96) & 1280 & 16 & 2.1 & 3.9 & 22.7 & 308,000 & 8192 & 39.5 \\
Aharonov--Bohm ring & Magnetic flux (64) & 956 & 20 & 1.1 & 3.1 & 17.2 & 199,000 & 4096 & 34.5 \\
Graphene ribbon & Gate voltage (64) & 1502 & 20 & 2.0 & 14.6 & 30.2 & 113,000 & 4096 & 41.1 \\
Six-lead Hall bar & Magnetic field (48) & 5760 & 48 & 6.1 & 67.9 & 122.7 & 14,000 & 1024 & 34.2 \\
Rashba strip & Spin--orbit coupling (64) & 3072 & 48 & 5.0 & 12.9 & 73.5 & 23,000 & 4096 & 32.7 \\
Planar junction (JJ) & Phase difference (48) & 2720 & 68 & 4.5 & 21.0 & 90.2 & 15,500 & 2048 & 32.8 \\
Point contact (QPC) & Gate voltage (48) & 8192 & 64 & 6.5 & 12.4 & 131.6 & 9,820 & 512 & 35.4 \\
3D Majorana wire & Zeeman energy (24) & 4000 & 100 & 3.6 & 29.0 & 135.6 & 7,950 & 1024 & 28.6 \\
\end{tabular}
\end{ruledtabular}
\end{table*}

We check numerical accuracy by comparing transmissions and
scattering matrices with stock Kwant in double precision. The transmission
$T_{ab}$ from sector $b$ to sector $a$
is the sum of $|S|^2$ over the corresponding channels.
A sector is a whole lead or a block of a lead with a conserved quantity,
such as an electron or hole sector. For $a=b$ we use the number
of incoming channels minus the total reflection.

We compared $T$ with stock Kwant~1.5 at $10{,}000$
random energies and parameter settings on smaller versions of the
nine devices in Table~\ref{tab:devices}. The largest absolute
difference $|\Delta T|$ in double precision (FP64) was $3.2\times10^{-10}$ on
the H100 and $8.4\times10^{-10}$ on the A100. Typical differences are much
smaller. For each device the median was at most $2\times10^{-14}$, and $99\%$ of
the differences were below $5\times10^{-12}$. At 90 points per GPU
we also compared the complex entries of the full scattering matrices
directly, without aligning phases or bases. The largest differences
were $1.52\times10^{-12}$ and $1.89\times10^{-12}$, respectively.
These transmission tests used \code{chain}. On the larger planar
devices of Sec.~\ref{sec:size}, \code{quadtree} and cuDSS agree to
$8\times10^{-11}$. On the three-dimensional ones, cuDSS agrees with
Kwant to better than $4\times10^{-12}$.

Rounding errors grow when the energy lies very close to a level of one
of the removed pieces. In double precision \code{Scan} therefore checks every
device of a Hermitian batch and solves the few that fail again in a different
way. In the disordered devices we checked, the largest difference from
Kwant was $3\times10^{-9}$ (Supplemental Material).

For GPUs with slow double precision, we provide two modes
that use lower precision for the device solve.
In \code{"mixed"} mode we factor the matrices in single
precision and reuse the factors to correct the solution with a
higher-precision residual~\cite{Carson2018,Haidar2018}. For large dense
matrix products we use the Ozaki scheme~\cite{Ozaki2012EFT,Ootomo2024},
which uses integer tensor cores to compute products at double-precision
accuracy. Small blocks use native double precision.

The \code{"float32"} mode uses single precision directly and
checks current conservation for Hermitian devices. Both modes repeat
failed calculations in double precision. On the small devices above,
the largest single-precision difference from Kwant was
$9.6\times10^{-4}$. In the largest cube of
Sec.~\ref{sec:size}, every single-precision calculation needed a
repeat. The Supplemental Material gives the checks and thresholds.

\section{Benchmarks}
\label{sec:benchmarks}

We compare end-to-end calculation times on one GPU and one CPU core
running stock Kwant. One calculation gives $T$ at one energy, parameter
setting and disorder realization. In Fig.~\ref{fig:devices}(b), stock Kwant
computes the lead modes for each realization, while \kg{} reuses the
common lead solutions across the batch. We estimate serial runtimes by
scaling sampled stock Kwant timings to the full workload. The Supplemental
Material gives the timing protocol and the GPU-MUMPS estimate.

\begin{figure*}[t]
  \centering
  \includegraphics[width=\textwidth]{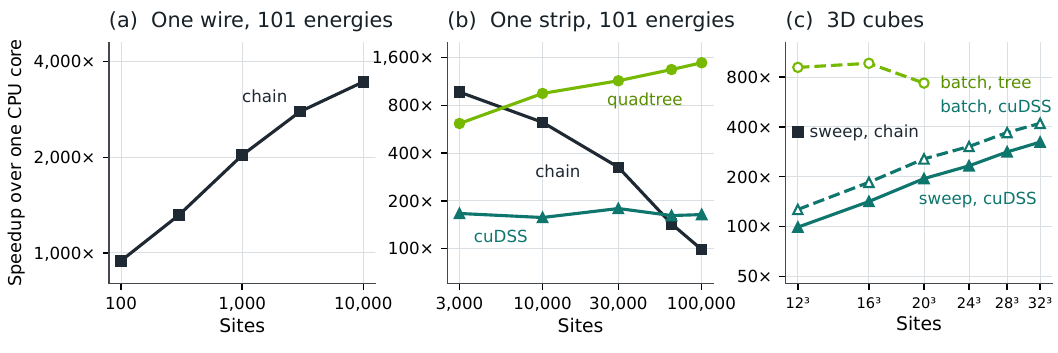}
  \caption{Speedup of the H100 over one CPU core as the device grows, in
  double precision. Solid lines and filled symbols show sweeps of a
  single device at $101$ energies. Dashed lines in (c) show batches of
  disordered cubes at one energy. (a)~Majorana wire with \code{chain}.
  (b)~Planar strip, about twice as long as wide, with each of the three
  solvers. (c)~Cube with cuDSS, with \code{chain} at $12^3$ sites,
  and with nested dissection in three dimensions (tree) up to $20^3$ sites. The tree batches contain
  $512$, $128$ and $64$ cubes and the cuDSS batches $64$ to $256$.
  Larger batches no longer help.}
  \label{fig:size}
\end{figure*}

\subsection{Nine devices}
\label{sec:ninedev}

We chose nine devices that differ in geometry and physics
(Table~\ref{tab:devices}). In three of them, barriers and gates control the
current. We sweep the energy for a double barrier, and the gate voltage for a
point contact and for a graphene ribbon with vacancies. Three more depend on a
magnetic field or on spin. Here we sweep the flux through an Aharonov--Bohm
ring, the field in a Hall bar with six leads, and the spin--orbit coupling of a
Rashba strip. The last three contain superconductors. We sweep the bias of a 1D
Majorana wire, the Zeeman energy of a 3D one, and the phase difference across a
planar Josephson junction.

Each sweep of a single device gives one curve with $24$ to $101$
points. One CPU core needs $1.1$ to $6.5$~s for it and the H100
$3.1$ to $67.9$~ms.
Figure~\ref{fig:devices}(a) shows the speedups. The double barrier gains most, $550\times$.
The point contact has the most orbitals, $8{,}192$,
and is the only device for which \code{Scan} selects \code{quadtree} here. Its
$48$ gate voltages take $12.4$~ms instead of $6.5$~s, a speedup of
$523\times$. The Hall bar gains least, but its curve is still
calculated $91\times$ faster.

One curve does not fill the GPU. A disorder average needs the same
device many times, so we now solve many copies in one batch, each with different
disorder [Fig.~\ref{fig:devices}(b)]. With enough copies all nine devices gain
more than $1{,}000\times$. The 1D wire reaches $85{,}319\times$, or about
$3{,}710{,}000$ wires per second. At this rate, a full day of calculations on one
core takes $1.0$~s. The 3D wire gains least, $1{,}079\times$, but the H100 still
solves about $8{,}000$ of them per second.

The gain depends mainly on the width of the device. From top to bottom
in Fig.~\ref{fig:devices}(b) the slices generally become wider (column $w$ of
Table~\ref{tab:devices}) and the speedup falls. With \code{chain}, the work to
eliminate a slice grows as $w^3$. The time $t_1$ of stock Kwant grows more
slowly. From the 1D to the 3D wire it increases only sixfold, although $w$ is
$25$ times larger.

In a batch, shorter wires gain even more. Going from $300$ to $100$ sites makes the
H100 $2.4$ times faster, but Kwant only $1.3$ times faster. The 100-site wire
therefore reaches our highest speedup, $152{,}777\times$ (Sec.~\ref{sec:batch}).

Kwant calculations are independent, so a user could instead run one on every
core of a workstation. On all 64 cores of an AMD Threadripper PRO 5995WX,
stock Kwant runs $29\times$--$41\times$ faster than on the reference core
($S_{64}$ in Table~\ref{tab:devices}). The right column of
Fig.~\ref{fig:devices}(b) shows how many of these workstations would match one
H100. For the 3D wire it takes $38$. For the 1D wire, one would need
$2{,}538$ of these 64-core workstations to equal the speed of one
H100.

MUMPS, the solver inside Kwant, also has a GPU
version~\cite{MUMPSguide}. We estimate that our batches are still
$1{,}000$ (3D wire) to $74{,}000$ (1D wire) times faster than one core with this
version (Supplemental Material). The matrix blocks of the nine devices are so
small that MUMPS keeps all of them on the CPU.

A complete study gains as well. For disordered Majorana
nanowires~\cite{Lutchyn2010,Oreg2010}, $512$ conductance maps like those used
to train neural networks~\cite{Taylor2024} take $2.9$~s instead of
$2.8$~h on one core (Supplemental Material).

\subsection{Sweeps of larger devices}
\label{sec:size}

We now return from batches to sweeps of a single device at $101$
energies, and make it larger (Fig.~\ref{fig:size}). The best solver depends on
the shape of the device.

\subsubsection{1D wires}
The speedup rises from $945\times$ at $100$ sites to $3{,}454\times$ at
$10^4$ sites [Fig.~\ref{fig:size}(a)]. Each round of
\code{chain} removes every second slice, so a wire that is $100$ times longer
needs only about seven more rounds. For its sweep the H100 takes only six
times as long as for the short wire, $11.7$~ms instead of $2.0$~ms, whereas Kwant
takes $21.5$ times as long.

\subsubsection{2D strips}
A larger strip is also wider, which favors \code{quadtree}
[Fig.~\ref{fig:size}(b)]. Its work grows as $N^{3/2}$, and that of \code{chain}
as $N^2$, so only the smallest strip is faster with \code{chain}. A sweep of the largest strip, with $100{,}352$ sites, takes $0.30$~s
with \code{quadtree} instead of an estimated $7.4$~minutes on one core, a
speedup of $1{,}486\times$. This is $9$ times faster than cuDSS, which solves
for the wave function in the whole strip.

\subsubsection{3D cubes}
A cube has wide slices. Only the smallest one is still swept with
\code{chain} [square in Fig.~\ref{fig:size}(c)]. The larger ones use cuDSS and
gain up to $324\times$. Batches of $64$ to $512$ disordered cubes gain more
(dashed lines). Up to $20^3$ sites \code{Scan} cuts
each cube along planes, as \code{quadtree} cuts a planar device along lines, and
reaches $970\times$. At $32^3$ sites cuDSS reaches $421\times$, or $73$~ms per cube
instead of an estimated $30.8$~s.

All of these sweeps reuse the leads of an earlier call. If the leads are
new, the sweep of the largest strip is still $831\times$ faster, but that of a
$16^3$ cube only $1.6\times$, because Kwant then calculates the leads for cuDSS
on the CPU.

Compared with the GPU version of MUMPS solving one device at a time on up to
$16$ CPU cores of the same H100 node, \kg{} is up to $1{,}470\times$ faster on the
wires, up to $250\times$ on the strips ($190\times$ on the largest in
Fig.~\ref{fig:size}), and up to $220\times$ on the cubes ($19\times$--$22\times$
with cuDSS). Even against $16$ parallel MUMPS processes, it stays up to
$105\times$ faster on wires and $34\times$ on strips (Supplemental Material).

\subsection{Batch size}
\label{sec:batch}

\begin{figure}[t]
  \centering
  \includegraphics[width=\columnwidth]{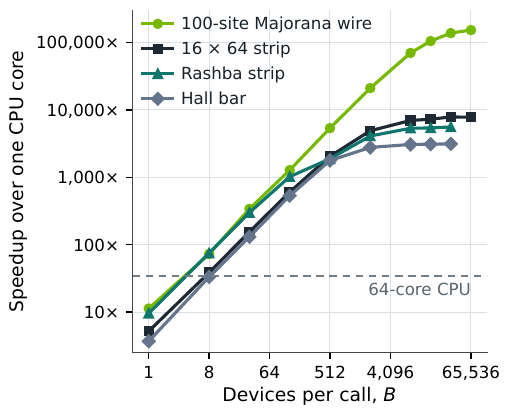}
  \caption{Speedup of the H100 over one CPU core against the number of
  devices per call, in double precision. The wire has $100$ sites and four
  orbitals per slice, the $16\times64$ strip has $16$, and the Rashba strip
  and the three-lead Hall bar have $24$. Each curve ends where a
  larger batch no longer helps, or at $65{,}536$ devices. The dashed line is the median of
  $S_{64}$ in Table~\ref{tab:devices}. The Rashba strip and Hall bar are
  smaller than their counterparts in that table.}
  \label{fig:batch}
\end{figure}

The speedup grows with the number of devices per call until the GPU is
full (Fig.~\ref{fig:batch}). For the $100$-site wire the H100 takes $1.65$~ms for $32$ copies and $1.67$~ms for $512$,
so the speedup rises from $339\times$ to
$5{,}355\times$. With $65{,}536$ wires it reaches $152{,}777\times$, our highest
speedup.

Larger devices need more work each, so fewer of them fill the GPU. The Hall bar
in Fig.~\ref{fig:batch} gains little beyond $2{,}048$ devices. Of the nine
devices in Table~\ref{tab:devices}, the 1D wire needs $32{,}768$ copies and the
point contact, with the most orbitals, only $512$ (column $B$). A batch should
therefore contain at least a few hundred devices, and thousands if they are
small.

\subsection{Other GPUs}
\label{sec:mixed-results}

\begin{figure}[t]
  \centering
  \includegraphics[width=\columnwidth]{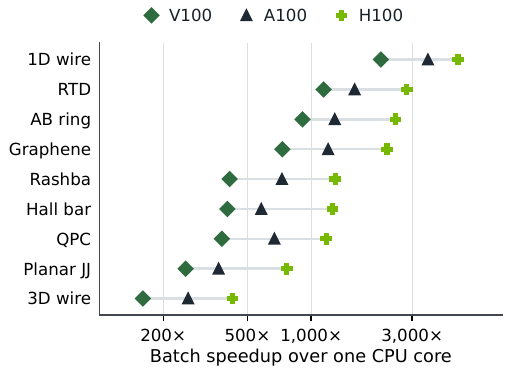}
  \caption{Batches of $64$--$512$ disordered devices on three GPUs in double
  precision, with the same batch size on every GPU. The H100 gains less than in
  Fig.~\ref{fig:devices}, where the batches are larger.}
  \label{fig:tiers}
\end{figure}

Figure~\ref{fig:tiers} compares three GPUs for the nine devices, with the
same batches of $64$ to $512$ copies on each. Even the oldest, the V100, runs $160\times$ (3D wire) to $2{,}133\times$
(1D wire) faster than one CPU core. The H100 is $2.3$--$3.1$ times faster than the V100 and
$1.4$--$2.2$ times faster than the A100.

The T4 is slow in FP64. For batches of 3D cubes on this GPU,
\code{"mixed"} mode is up to $1.68$ times faster than \code{"float64"}.
For these batches the transmission differences from
native FP64 are below $2\times10^{-12}$ (Supplemental Material).

\section{Conclusion}
\label{sec:conclusion}

Kwant made quantum transport simulations easy to set up, but it solves one
scattering problem at a time, and a disorder average or a conductance map needs
thousands of them. \kg{} solves them together on a GPU. It is backward
compatible with Kwant, so an existing script keeps its lattice, leads and
analysis. A few more lines of code are enough to solve thousands of devices at
once.

The scattering problems in a sweep or disorder ensemble share
the same device graph, so we plan the calculation once for the whole
batch. For wires and planar devices, we eliminate the interior and
retain its effect in a smaller scattering problem at the contacts.
The same elimination rule applies to lead cells, wire slices, and
planar tiles. For irregular geometries and large three-dimensional
devices, we use batched sparse factorization.

With these solvers, one H100 runs batches of all nine devices more than
$1{,}000$ times faster than Kwant on one CPU core, and narrow devices gain
most. In Sec.~\ref{sec:intro} we considered a map of $100\times100$ points for
$100$ disorder realizations. This is a million calculations, which take
between $5$ and $38$~hours on one core, depending on the device. The
H100 needs about two minutes for the slowest of the nine devices and $0.27$~s for the fastest. The transmissions typically agree with
Kwant to a few $10^{-12}$ or better.

Large three-dimensional devices gain less,
because fewer of them fit into the GPU memory, and because sweeps with new leads
wait for Kwant to calculate the lead modes on the CPU. The transmissions
need only the lead self-energies, which the reduction of Sec.~\ref{sec:leads} could
provide on the GPU.

Disorder studies can now cover many more realizations, and a whole
average can be recalculated within seconds when a gate voltage or a magnetic
field changes. For Majorana nanowires, these simulations can
generate conductance maps to train neural networks to infer
disorder~\cite{Taylor2024} and estimate topological
indicators~\cite{TaylorDasSarma2025,TaylorDasSarma2025Mitigating}. Such models could help interpret
conductance measurements in nanowire experiments.
One can also search directly for disorder that reproduces the measured map.
Simulated maps can also help interpret measurements at higher
temperatures. For instance, a model trained on paired simulations at two
temperatures can recover low-temperature conductance from thermally
broadened data~\cite{TaylorEtAl2026}.
Kwant made it easy to simulate one device. \kg{} makes it just as easy to
simulate thousands of them.

The \kg{} code is available at
\href{https://github.com/jtaylormade/KwantGPU}{\nolinkurl{https://github.com/jtaylormade/KwantGPU}}.

\begin{acknowledgments}
This work is supported by the Laboratory for Physical Sciences.
We also thank \href{https://hpcc.umd.edu}{UMD HPC Zaratan} for computational
resources provided. We used OpenAI's \mbox{ChatGPT} and Google's Gemini Neon as
primary AI orchestrators, with Claude, DeepSeek, and Muse Ember serving as
subagents, to assist in the development, testing, and documentation of
\kg{} and the preparation of this manuscript.
The authors take full responsibility for the work.
\end{acknowledgments}

\bibliography{prb_refs}

\end{document}


\title{Supplemental Material for {KwantGPU: Drop-in GPU acceleration of Kwant for quantum-transport parameter sweeps and disorder ensembles}}
\author{Jacob R. Taylor}
\author{Sankar Das Sarma}
\affiliation{Condensed Matter Theory Center and Joint Quantum Institute, Department of Physics,
University of Maryland, College Park, Maryland 20742-4111 USA}
\date{\today}
\maketitle

\section{From Kwant mode matching to a sparse device solve}
We derive Eq.~(4) of the main text from the matching equation, Eq.~(2). For incidence in channel $m$ we set $\mathbf a=e_m$, the $m$th
column of the identity. Denote the resulting device and lead
amplitudes by $\psi_m$ and $q_m$. We label the blocks of the
matching equation so that we can follow the elimination,
\begin{equation}
 \begin{pmatrix}H_S-EI&B\\ C&D\end{pmatrix}
 \begin{pmatrix}\psi_m\\q_m\end{pmatrix}=
 \begin{pmatrix}f_m\\b_m\end{pmatrix}.
 \label{eq:augmented}
\end{equation}
In the cell basis the two rows have the blocks
\begin{align}
 B&=V_{LS}^\dagger U_{\rm out}\Lambda_{\rm out},&
 f_m&=-V_{LS}^\dagger U_{\rm in}\Lambda_{\rm in}e_m,\nonumber\\
 C&=V_{LS},\quad D=-V_L U_{\rm out},&
 b_m&=V_L U_{\rm in}e_m .
 \label{eq:matchblocks}
\end{align}
Here $f_m$ and $b_m$ are the incident terms in the device and
lead equations, respectively.
For rank-deficient hopping Kwant uses a singular value decomposition
to keep only independent matching conditions. In what follows
$B,C,D,f_m,b_m$ refer to the blocks in these independent coordinates. If $D$ is still singular, we cannot eliminate $q_m$. \code{Scan} then uses another solver for a transmission sweep and reports an error for a disorder batch.

\subsection{Eliminating the lead amplitudes}
The lower row of Eq.~\eqref{eq:augmented} reads
$C\psi_m+Dq_m=b_m$. Since the leads couple only through the
device, $D$ is block diagonal in the leads. For nonsingular
boundary blocks we can therefore solve separately in each lead,
\begin{equation}
 q_m=D^{-1}b_m-D^{-1}C\psi_m .
 \label{eq:recover}
\end{equation}

\subsection{Forming the device equation}
Substituting Eq.~\eqref{eq:recover} into the top row gives
\begin{gather}
 (H_S-EI)\psi_m+B(D^{-1}b_m-D^{-1}C\psi_m)=f_m,\nonumber\\
 (H_S-EI-BD^{-1}C)\psi_m=f_m-BD^{-1}b_m .
 \label{eq:batchedrow}
\end{gather}
Multiplying
both sides by $-1$ gives the form in the main text,
\begin{equation}
 \left[EI-H_S-\sum_l\Sigma_l\right]\psi_m=s_m ,
 \label{eq:batcheddevice}
\end{equation}
where the self-energies and source are
\begin{equation}
 \sum_l\Sigma_l=-BD^{-1}C,\qquad s_m=BD^{-1}b_m-f_m .
 \label{eq:batchedsource}
\end{equation}
Inserting the blocks of Eq.~\eqref{eq:matchblocks} gives
$\sum_l\Sigma_l$ and $s_m$ in Eq.~(4) of the main text in terms of
Kwant's lead modes.

\subsection{What the batch shares}
We group systems with the same device sparsity pattern. Opening or closing a propagating
channel changes the number of right-hand sides. We pad each
lead's source columns with zeros to the largest count in the
group and discard the padding after the solve.

\section{Graph reduction in detail}
\subsection{Relation to tensor networks}
The graph update in Eq.~(6) of the main text follows from contracting a tensor network~\mbox{\cite{Orus2014}}. Let
$\psi$ be an integration variable instead of the solution. Up to a constant, the
inverse of $A=E-H_S-\sum_l\Sigma_l$ is the second moment of the Gaussian weight
$e^{i\psi^\dagger A\psi}$, where $E$ has a small positive imaginary part. This weight is a product of
one factor $e^{i\psi_i^\dagger A_{ii}\psi_i}$ for each node and one factor
$e^{i\psi_i^\dagger A_{ij}\psi_j}$ for each direction of an edge. The factors
are the tensors of the network, and the values of $\psi_i$ are the index they
share. To contract node $k$ we integrate over $\psi_k$. With
$\chi_k=\sum_jV_{kj}\psi_j$ and
$\bar\chi_k=\sum_i\psi_i^\dagger V_{ik}$, completing the square gives
\begin{equation}
 \begin{aligned}
 &\int\! d\psi_k^\dagger\,d\psi_k\;
 e^{i[\psi_k^\dagger(E-h_k)\psi_k-\psi_k^\dagger\chi_k-\bar\chi_k\psi_k]}\\
 &\qquad\propto\; e^{-i\bar\chi_k(E-h_k)^{-1}\chi_k}.
 \end{aligned}
 \label{eq:gaussian}
\end{equation}
The exponent on the right contains the products
$V_{ik}(E-h_k)^{-1}V_{kj}$ and changes $h_i$ and $V_{ij}$ exactly as in
Eq.~(6) of the main text. The network stays Gaussian after every step, so we store
only these matrices~\cite{Kraus2010}. 

\subsection{Lead self-energies}
\label{sec:leads}

\subsubsection{Choosing the lead calculation}
If a lead has a conserved quantity, we treat each of its sectors separately. When the hopping between cells is a nonzero multiple of the identity,
we diagonalize the cell Hamiltonian once per distinct cell. This
leaves one scalar quadratic per transverse channel. Within a
propagating band we select the root carrying current away from
the device. Outside the band we choose $|\lambda|<1$. The
retarded limit fixes the root at a band edge.
For other square hopping blocks
with at most four orbitals, we use the doubling method of
L\'opez Sancho, L\'opez Sancho, and Rubio~\cite{Sancho1985}.

For square blocks of 5 to 160 orbitals on the GPU we can first
double at real energy and solve a smaller eigenproblem for the
remaining coupled states. We use complex-energy doubling for small
batches or when this reduction fails its checks. Rectangular
hoppings and larger nonscalar blocks use Kwant's mode solver.

\subsubsection{Complex-energy doubling for small blocks}

For one lead block, $h$ and $v$ are the blocks of $H_L$ and $V_L^\dagger$.
We take 21 doubling steps at each of six energies $E+ij\eta$, $j=1,\ldots,6$.
The initial $\eta$ is $4\times10^{-4}$ times the largest absolute
entry of $h-EI$ or $v$. We extrapolate to the real axis using the first
five values and again using all six. The device solve uses the
extrapolated self-energy at real energy.
For a contact matching the lead, the self-energy satisfies
\[
 \Sigma=v(EI-h-\Sigma)^{-1}v^\dagger .
\]
We refine the six-point estimate by one Newton step on this
equation. In units of the same energy scale, the largest absolute
entry of the change from the five-point estimate must be at most
$2\times10^{-11}$ and that of the equation residual at most
$2\times10^{-13}$. Failed blocks are retried with $\eta$ divided
by 16 and then, if necessary, recomputed with Kwant's CPU modes.

\section{Supported calculations and choice of solver}
\label{sec:api}

\subsection{CPU and GPU support}
\kg{} accelerates scattering matrices and transmissions, and in native double
precision also \code{wave\_function}, \code{ldos} and \code{greens\_function}.
\code{Scan} offers the same three methods for sweeps and for batches of
disordered devices. Wave functions and local densities of states (LDOS) need the
amplitudes on every site, which we recover by reversing the elimination of
\code{chain} or \code{quadtree}, or solve for directly with cuDSS. For this \code{chain} and \code{quadtree} keep the contacts and recover each removed block in reverse order with Eq.~(5) of the main text, using the matrices saved at each step. Retarded
Green's functions need only the contact solve. 

\subsection{Parameters that differ between devices}
\code{batch\_devices} takes per-device callback parameters in \code{device\_params}.
With \code{compile=True} the GPU evaluates supported expressions for all devices.
For callbacks it cannot trace, such as functions that branch on a
parameter, Python assembles each Hamiltonian.
If a parameter changes the leads, we solve each device separately.
For random hoppings, magnetic flux and spin-orbit
coupling in strips, cubes, graphene and three-terminal devices, the transmissions
agreed with stock Kwant to $7\times10^{-12}$.

\begin{table}[!tbp]
\caption{Automatic GPU selection for sector totals. A sweep has
$n_p$ energy and parameter settings. For a batch with $B$ disorder
realizations we count $Bn_p$ points. A chain has $L$ slices of
width $w$ orbitals. All choices require a supported plan. The text gives the exceptions.}
\label{tab:routing}
\begin{ruledtabular}
\begin{tabular}{p{0.20\columnwidth}p{0.72\columnwidth}}
Solver & Selection rule \\
\colrule
\code{quadtree} & Planar positions and at least two compatible
leads with disjoint contacts. Sweeps require 20,000 sites and
eight points, with the point count waived if there is no compact
plan. Batches require 8,000 sites. These are minimum counts. \\
cuDSS & Use in place of a chain for at least eight points,
$L-1\le\max(12,2\sqrt{w})$ links and $w\ge160$ for a sweep
or $w\ge128$ for a batch. Also try if no compact plan exists. \\
\code{chain} & Use the block-tridiagonal plan when the above
rules do not select another solver. \\
\end{tabular}
\end{ruledtabular}
\end{table}

\subsection{Automatic routing}
\label{sec:routing}

For transmission sweeps and disorder batches, \code{Scan} first
tries \code{quadtree} for eligible planar devices. Otherwise a
chain plan supplies the slice width and length used to choose
between \code{chain} and cuDSS (Table~\ref{tab:routing}). When no
compact plan is available we try batched cuDSS independently of
width and point count. This requires cuDSS and leads that supply
modes. A lead specified by its self-energy alone is ineligible.

For a local gate sweep, \code{Scan} can retain just the contacts
and the orbitals affected by parameter changes if together they
account for at most 256 orbitals and at most half the device.
It reuses the reduction of the rest at fixed energy. Above eight
distinct energies a transmission sweep can switch to a chain
plan. 

\subsubsection{Prepared trees for batches}
A batch of disordered devices at one energy uses the same tree in every call. For at least 32 such devices in double precision
\code{Scan} therefore prepares the tree once and changes only the on-site
energies and the hoppings that differ between devices. This also works in three dimensions, where the cuts are planes. It
requires a Hermitian device whose leads share no contact orbitals. There are
three versions.

A large planar device from $8{,}000$ sites uses the first version if its
Hamiltonian is real. The interior is then eliminated in real arithmetic, which
takes about a quarter of the multiplications, and the complex lead
self-energies enter at the end. The second version is for complex
Hamiltonians and for some smaller planar devices, such as the large AB ring,
Rashba strip, planar junction and Hall bar of the benchmarks (the Rashba strip and the junction only in the smaller batches of Fig.~8). 

The third version is augmented partial factorization~\cite{Lin2022}. It adds
the lead self-energies first and eliminates all sites, including the contacts.
The matrix that remains has one row per propagating channel. This helps when
wide contacts carry few channels. \code{Scan} uses it for three-dimensional
devices with one orbital per site, two leads and $256$ to $800$ contact sites,
and for devices with at least three leads whose contacts hold at least a tenth of
the sites and at least $128$ sites.

On the H100, energy sweeps of real planar devices use \code{quadtree} already
from $8{,}000$ sites if each of the two contacts has at least $56$ sites. This holds in double precision for at least eight points and one orbital per site. For these sweeps the tree halves each region until a tile contains at most $48$ orbitals or a single site.

We set the limits in Table~\ref{tab:routing} from timings of the benchmark
devices. For a very different device another solver may be faster.

\section{Precision modes}
\label{sec:precision}

\subsection{Native double precision (\texttt{"float64"})}

\subsubsection{Checks of each device}
\label{sec:precision-checks}
When $E$ lies close to an energy level of a removed piece, the matrix
$E-h_k$ of that piece is nearly singular and rounding errors grow. The
transmission can then be wrong although current is still conserved. For
Hermitian systems on the GPU we therefore test every calculation and repeat the
few that fail.

In a disordered device these errors are too small to matter. Of $3.4$ million
calculations for disordered devices, mostly the 1D wire, $705$ failed a test.
Without a repeat they differed from stock Kwant by typically less than $10^{-11}$
and at most $2.2\times10^{-8}$. In a clean device the error can be large, because
many pieces can have a level at the same energy. For the clean strips of Fig.~6 of
the main text this happens at one of the $101$ energies. Without the tests the
transmission would be wrong by $16$ to $91$ there.

The \code{quadtree} solver records the largest entry of any reduced block, in the
energy units of the Hamiltonian, and the smallest ratio between the smallest and
largest pivot of an LU factorization. A calculation passes if the first stays
below $5\times10^5$ ($10^5$ for the augmented partial factorization), the second
stays above $5\times10^{-7}$ and each lead sector conserves current to a relative
accuracy of $10^{-9}$. The \code{chain} solver requires a pivot ratio above
$10^{-6}$ and the same conservation of current. Among about $1{,}700$
disordered calculations that passed and that we compared with stock Kwant, the
largest error was $3.0\times10^{-9}$. For clean devices with $E$ placed on the
levels of their pieces it was $5\times10^{-8}$.

A repeat uses a different order, so that other pieces are removed.
\code{quadtree} shifts the cuts between its tiles and uses larger ones.
\code{chain} shifts its cuts or, with two leads, removes the slices one after
another from the ends. If this fails as well, the last resort is stock Kwant, after
an attempt with cuDSS in the case of \code{quadtree}. For clean strips
\code{quadtree} knows the levels in advance. It keeps the affected modes until it
solves for the contacts, and needs no repeat.

For cuDSS we insert the solution into $Ax=b$ and compute the relative residual
$\|Ax-b\|_F/\|b\|_F$. If it exceeds $5\times10^{-11}$ we refine the solution of that
device, and use stock Kwant if necessary. We also test that its scattering matrix
conserves current.

\subsection{FP64 accuracy from low-precision hardware (\texttt{"mixed"})}
\label{sec:mixed}

\subsubsection{Dense solves}
Small blocks use native FP64. For larger blocks we emulate
high-precision products using integer products on INT8 tensor
cores~\cite{Ozaki2012EFT,Ootomo2024}. The first two corrections
use six and then eight digits of the solution in base 128.

To check convergence we measure the largest absolute real or
imaginary component of each correction and of the updated
solution. Write $d_1$ and $d_{\rm last}$ for the first and most
recent correction sizes and $X$ for the solution size. For
nonzero $X$ the two tests are
\[
 \rho=\frac{d_1}{X}\le 10^{-3},\qquad
 \rho\,d_{\rm last}\le 10^{-13}X .
\]
The first estimates contraction, the second the error remaining
after the last correction. We allow one more eight-digit step
with the same $\rho$ if only the second test fails. Failed solves
revert to native FP64.

\subsubsection{Sparse solves}
For cuDSS we compute the residual directly in FP64. The relative residual for nonzero $b$ is
$\|b-Ax\|_F/\|b\|_F$. The Frobenius norm is the square root
of the sum of squared moduli over all entries of one system,
including all right-hand sides. With $b=0$ we require a zero
residual. Up to four steps target $5\times10^{-12}$. We recompute
in FP64 if the final relative residual exceeds $10^{-9}$, if a
result is nonfinite or if the unitarity check fails. For a
Hermitian system with all outgoing channels retained, we test
whether the largest absolute entry of $S^\dagger S-I$ exceeds
$10^{-8}$.

\subsection{Single precision (\texttt{"float32"})}

The \code{"float32"} mode performs the device elimination and the contact
solve in single precision (\code{complex64}). Most lead calculations
use FP64. Wide leads can use FP32 reduction, and the quadtree
solver casts contact blocks to the solve precision. Below, $M_a$ counts the incoming channels of sector $a$ and $R_{aa}$ is the reflection back into it. Failed checks
trigger a retry in FP64. For Hermitian systems the \code{chain} engine tests conservation of
the sector transmissions (each diagonal entry $M_a-R_{aa}$ must equal the sum
of the off-diagonal entries in its column) with a relative tolerance of
$10^{-4}$, the \code{quadtree} engine uses a tolerance of $10^{-3}$ together
with stability checks, and the cuDSS engine applies a unitarity test with
tolerance $10^{-3}$ where it is eligible. 
For a $32^3$ cube an unchecked FP32 run produced transmission
errors of up to $8{,}902$ in a sweep and $185$ in a batch. With the checks
enabled, every point was flagged and recomputed in FP64 (16 of 16 sweep points
and 8 of 8 batch devices), leaving maximum differences of $7.1\times10^{-15}$
and $4.4\times10^{-6}$. 

\section{Checks and benchmark protocol}
\subsection{Edge cases}
\label{sec:edge}

Ten dedicated edge cases pass with maximal deviations of $T$ from stock Kwant below
$2\times10^{-14}$. These cover singular inter-cell hopping in the leads, degenerate lead
modes, an energy near a band edge ($10^{-6}$ above a subband edge), leads with
no propagating modes, a narrow resonance, strong disorder, a disconnected
scattering region, leads of different widths, conserved spin sectors, and
electron and hole sectors in normal Bogoliubov--de Gennes (BdG) leads.

At all $48$ QPC gate voltages, \code{quadtree} agreed with stock
Kwant to within $1.4\times10^{-13}$ in transmission.

\subsection{Models of the nine devices}
\label{sec:devices}

We define the nine devices of Table~II of the main text at the large size
used in Fig.~1. The medium devices use the same models with fewer
sites and, for some, a different energy or sweep range.

Unless stated otherwise, a device is a square lattice of length $\times$ width
sites with on-site energy $4t$ and nearest-neighbor hopping $-t$. The bottom
of its band is then at zero energy. We set $t=1$ and measure lengths in
lattice constants. Current flows along $x$ between two leads, which continue
the clean device to the left and right.

The three superconducting devices use the BdG Hamiltonian, where the Pauli
matrices $\tau$ act on electrons and holes and $\sigma$ on spin. Their on-site
term is $(\epsilon_0-\mu)\tau_z+V_Z\sigma_x$ with chemical potential $\mu$ and
Zeeman energy $V_Z$, where $\epsilon_0$ is $2t$, $4t$ and $6t$ in one, two and
three dimensions. The hoppings are $-t\tau_z-i\alpha\tau_z\sigma_y$ along $x$,
$-t\tau_z+i\alpha\tau_z\sigma_x$ along $y$ and $-t\tau_z$ along $z$, where
$\alpha$ is the spin--orbit coupling. A static pairing $\Delta$ adds
$\Delta\tau_x$. The leads have no pairing, so electrons and holes are separate
channels.

For the disordered copies we shift the on-site energy of each site by an independent Gaussian
random number, with opposite signs for electrons and holes. Its standard deviation is $0.50$~meV for
the 1D wire and, in units of $t$, $0.10$ for graphene, the planar JJ and the 3D wire and $0.15$ for the
other five devices.

\subsubsection{1D wire}
A chain of $300$ sites ($100$ in Fig.~7) spaced by $10$~nm models a semiconductor nanowire
coupled to a superconductor~\cite{Lutchyn2010,Oreg2010}. It has $t=25.1$~meV
(effective mass $0.0152\,m_e$), $\alpha=2.5$~meV, $\mu=0.3$~meV and
$V_Z=0.58$~meV. A Gaussian random potential with a standard deviation of
$1$~meV, smoothed over $30$~nm, adds to $-\mu$. In place of a static pairing,
each site has the retarded self-energy
\[
 \Sigma(\omega)=-\lambda\,
 \frac{\omega+\Delta_0\tau_x}{\sqrt{\Delta_0^2-\omega^2}}-i\eta ,
\]
where $\omega$ is the bias energy, $\lambda=0.2$~meV is the coupling to the
superconductor and $\eta=10^{-4}$~meV is a weak absorption. The gap
$\Delta_0=0.2\,[1-(V_Z/2~\mathrm{meV})^2]^{1/2}$~meV shrinks with the Zeeman
energy and is $0.19$~meV here. For $|\omega|>\Delta_0$ we take the retarded branch of the square root. The bias runs from $-0.24$ to
$0.24$~meV. The two sites at each end are $10$~meV barriers without
the smoothed potential or the self-energy. The leads have $\mu=25$~meV.

\subsubsection{RTD}
The resonant tunneling diode has $80\times16$ sites. Two barriers of height
$1.8$, each two sites thick, enclose a well of eight sites at the center. We
sweep the energy from $0.15$ to $1.8$.

\subsubsection{Graphene}
A honeycomb ribbon with armchair edges is $36$ lattice constants long and $18$
wide. Its on-site energy is zero instead of $4t$. We remove $1\%$ of the
interior sites at random and add a fixed on-site disorder drawn uniformly
between $-0.025$ and $0.025$. A smooth gate raises the potential of the middle
half of the ribbon by $0.05$ to $1.15$. The energy is $0.46$.

\subsubsection{AB ring}
The Aharonov--Bohm ring has inner radius $16.5$, outer radius $24$ and leads
seven sites wide. A perpendicular magnetic field multiplies the hopping along
$x$ by the Peierls phase $e^{-i\phi y}$, where $\phi$ is the phase per
plaquette. The sweep covers two flux quanta $h/e$ through a circle with the
mean radius of the ring. The leads have no field, and the energy is $0.65$.

\subsubsection{Rashba}
A spinful strip of $64\times24$ sites has the hoppings
$-1-\tfrac{i}{2}\alpha\sigma_y$ along $x$ and $-1+\tfrac{i}{2}\alpha\sigma_x$
along $y$. We sweep $\alpha$ from $0$ to $1.2$ at energy $1.35$. The leads
have no spin--orbit coupling and a Zeeman term $0.25\sigma_z$, so the
transmission is resolved by spin.

\subsubsection{QPC}
The quantum point contact has $128\times64$ sites. Two gates $48$ sites long
leave an opening about $31$ sites wide. We use the analytical potential of such
gates~\cite{Davies1995} at a depth of about five sites and with a gate
strength of $0.85$. A second gate across the whole strip, $38$ sites long and
about ten sites above it, adds a barrier with a strength swept from $1.6$ to
$0.05$. Both potentials go smoothly to zero before the leads. The energy is
$0.37$.

\subsubsection{Planar JJ}
The planar Josephson junction has $40\times17$ sites. A normal strip five
sites wide runs along $x$ between two superconducting strips six sites wide.
Their pairing terms are
$\Delta[\cos(\varphi/2)\tau_x\mp\sin(\varphi/2)\tau_y]$ with $\Delta=0.25$ and
the upper sign for the upper strip. We sweep the phase difference $\varphi$
from $0$ to $2\pi$ with $\mu=0.8$, $\alpha=0.35$, $V_Z=0.2$ and energy $0.05$.

\subsubsection{Hall bar}
The Hall bar has $120\times48$ sites and six leads. Two carry the current. Two
voltage probes on each side, $12$ sites wide, are centered at one quarter and
three quarters of the length. The magnetic field enters as in the AB ring, but
here it extends into all six leads. We sweep the phase per plaquette from
$0.035$ to $0.18$ at energy $0.95$.

\subsubsection{3D wire}
The 3D wire is a cubic lattice of $40\times5\times5$ sites with $\mu=1.2$,
$\alpha=0.25$, $\Delta=0.25$ and energy $0.05$. We sweep $V_Z$ from $0$ to
$0.8$. The orbital effect of a magnetic field enters through Peierls phases of
$0.05$ per plaquette in the $yz$ plane and $0.02$ in the $xy$ plane, with
opposite signs for electrons and holes.

\subsection{How we measured the speedups}
\label{sec:setup}

We divide the time on one CPU core by the time on one GPU for the same
number of calculations. End-to-end timing starts with a finalized device
and measures the complete call through the resulting transmissions.
Both programs use compiled code. KwantGPU reuses the device plan and
caches its compiled CUDA kernels before timing. We report the median
of at least three calls for GPU sweeps and batches. On the CPU we timed
\code{kwant.smatrix} and extraction of $T$ on an Intel Xeon Platinum 8468
with stock Kwant~1.5.0, the conda-forge CPU build of MUMPS~5.8.2,
and one BLAS thread.

\subsubsection{Sweeps and batches}
The sweeps in Fig.~1(a) include the lead calculation. Reusing the lead
solutions at the same energies and lead parameters raises the speedups
from $91$--$550$ to $252$--$1{,}377$.

For Fig.~1(b) each device has independent disorder at the midpoint of
the sweep. We doubled the batch size until the rate stopped rising or we reached
$65{,}536$ devices. We report
the highest rate. In Table~II, $B$ is the smallest batch that reaches
$95\%$ of this rate. The disorder and results stay on the GPU.
Transferring them would add up to $29\%$. The CPU time per device is
the median over eight disorder realizations.

\subsubsection{Checks}
We repeated the fastest batch of each device with a second solver.
We checked the eight largest disagreements and $16$ random devices
against stock Kwant. The timings exclude retries. When a calculation
failed a check, we drew a new disorder realization or shifted the sweep
energy or parameter by at most $3\times10^{-4}$. With the original
energies the largest strip in Fig.~6 took $0.31$~s instead of $0.30$~s.
For $466{,}944$ calculations of the 1D wire, $109$ retries added $5\%$.

\subsubsection{Larger devices}
The sweeps in Fig.~6 reuse lead solutions from an earlier call at the
same energies and lead parameters. We swept $101$ evenly spaced energies from $-0.24$ to
$0.24$~meV for the wires and from $0.5$ to $2.5$ for the strips and
cubes. The cube batches used energy $1.516$ and uniform disorder
between $-0.15$ and $0.15$. To compare solvers we lifted the usual
limits of $160$ orbitals per slice for \code{chain} and $64$~MiB of
GPU memory for stored leads.
We estimated the CPU time for each sweep
from one to eight stock Kwant calculations. The strips and cubes ran
on a different CPU whose model we did not record. For the two smallest
strips and cubes the times agreed with the Xeon timings within $15\%$.

\subsubsection{CPU calibration for Fig.~7}
For each curve we timed eight disorder realizations five
times on one pinned core. To compare runs we timed the same $120$-site wire
in each and scaled the medians by the ratio of its original time to
its time in that run.

\subsubsection{Hardware}
The H100 (80~GB), A100 (40~GB) and V100 (32~GB) belong to the Zaratan
cluster~\cite{Zaratan}. The L4 (24~GB) and T4 (16~GB) are cloud instances.
The 64-core workstation hosts the RTX A6000 (48~GB) and ran $64$
independent Kwant processes for Fig.~1(b). All GPUs used CuPy~13.6.0
and CUDA~12.9. Figure~8 uses the default wire solver on all three GPUs.
The A100 and V100 ran an earlier version that agreed in speed with the
current version on the H100 within $2\%$.

\begin{table}[!tbp]
\caption{Time to generate the $512$ conductance maps in double precision.
The times include work on the host CPU,
which differs between the machines. The L4 and T4 ran an earlier version of
the solver.}
\label{tab:dataset}
\begin{ruledtabular}
\begin{tabular}{lrrrrr}
GPU & H100 & A100 & V100 & L4 & T4 \\
\colrule
Time (s) & 2.86 & 4.29 & 4.91 & 7.38 & 12.96 \\
\end{tabular}
\end{ruledtabular}
\end{table}

\subsection{Conductance maps of the Majorana wire}
\label{sec:wire}
In the 100-site wire the sectors are left electron, left hole,
right electron and right hole, in that order. A subscript $be$
denotes electrons in lead $b$, and $bh$ denotes holes. With an
electron incident from $b$ the local and nonlocal conductances
in units of $e^2/h$ are
\[
 \begin{aligned}
 G_{bb}&=T_{be,be}+T_{bh,be},\\
 G_{ab}&=T_{ae,be}-T_{ah,be},\qquad a\ne b .
 \end{aligned}
\]
Here $T_{be,be}=M_{be}-R_{be,be}$ includes the incident channel count. Reflected
holes add to the local conductance. At the opposite contact
transmitted electrons and holes enter with opposite signs.
Injecting from the left and then the right gives
$G_{LL},G_{RL},G_{RR},G_{LR}$.

Table~\ref{tab:dataset} gives the times to generate
$512$ maps. On $64$ random points the conductances agree with
stock Kwant to $4.5\times10^{-13}\,e^2/h$.

The wire follows the 1D model of Sec.~\ref{sec:devices}. We include
the superconducting self-energy and the absorption $-i\eta$ in $H_S$ at
each bias energy.
The graph elimination still applies. Current can leave the
two normal leads' channel space, so we disable the unitarity
test.

For each of 32 correlated disorder realizations we used uniform
grids of 16 chemical potentials from 0 to 0.8~meV, 32 Zeeman
energies from 0 to 1.8~meV and 32 bias energies from $-0.25$
to $0.25$~meV. We timed one complete loop,
including transfer of $T$ to the host and evaluation of the four
conductances. The maps cover $524{,}288$ calculations.
Stock Kwant~1.5.0 with MUMPS took $2.84$~h to generate all $512$
maps on one pinned Intel Xeon Platinum 8468 core. This wall time includes
model construction, the scattering calculation at every point and
extraction of the four conductances.

\subsection{Additional GPU timings}

\begin{figure*}[t]
  \centering
  \includegraphics[width=\textwidth]{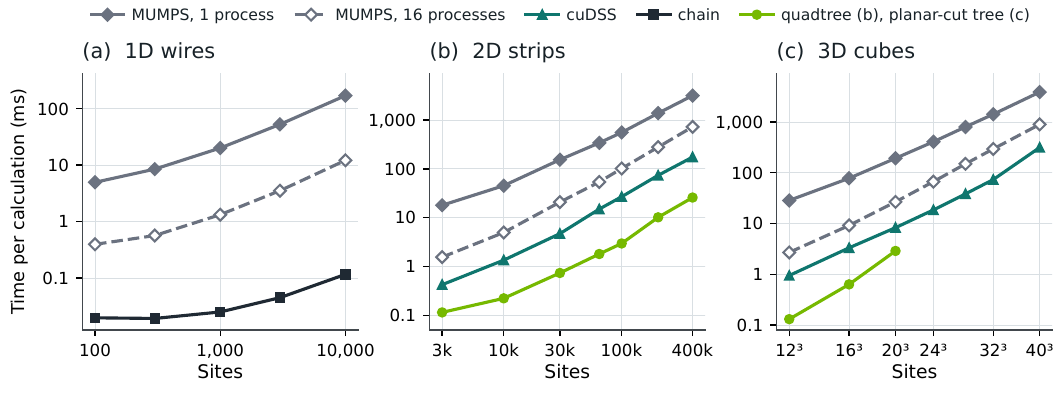}
  \caption{Time per calculation of \kg{} and of MUMPS~5.9.2 with its GPU support on
  the same H100 node, in double precision without the lead modes. Filled gray
  symbols show the fastest setting of a single MUMPS process on up to $16$ CPU
  cores, open symbols $16$ processes with one core each. For \kg{} we
  show the faster of a sweep of $101$ energies and a batch of disordered
  devices, at most $32$ of them for the two largest strips and $4$ for the
  largest cube.}
  \label{fig:mumpsgpu}
\end{figure*}

The \code{"mixed"} mode helps most for 3D cubes, because cuDSS can factor
their matrices entirely in FP32. Table~\ref{tab:mixed} gives
the timings and errors of the batches.
We compare each precision with native FP64 on the same GPU
and workload. For the nine batched devices on the L4
and T4, separate native and mixed runs gave time ratios of
$0.77$--$1.23$ (native over mixed). 

\begin{table}[!htbp]
\caption{3D cuDSS timings for disordered batches in native FP64
and mixed precision. The speedup is the ratio of the two times.
We used $B=16$ for $12^3$ and $16^3$, and $B=8$ for $20^3$.
The last column gives the largest difference from native FP64.
No sample needed the FP64 fallback. The L4 measurements used an earlier
version of the solver.}
\label{tab:mixed}
\begin{ruledtabular}
\begin{tabular}{llrrrr}
GPU & Cube & FP64 & Mixed & Speedup & $\max|\Delta T|$ \\
 & & (ms) & (ms) & & \\
\colrule
L4        & $12^3$ & 68.6  & 47.3  & 1.45 & $1.0\times10^{-12}$ \\
          & $16^3$ & 241.7 & 125.7 & 1.92 & $2.9\times10^{-13}$ \\
          & $20^3$ & 343.6 & 211.6 & 1.62 & $6.9\times10^{-13}$ \\
T4        & $12^3$ & 114.5 & 83.0 & 1.38 & $5.4\times10^{-13}$ \\
          & $16^3$ & 387.4 & 231.1 & 1.68 & $6.7\times10^{-13}$ \\
          & $20^3$ & 558.1 & 424.1 & 1.32 & $1.3\times10^{-12}$ \\
\end{tabular}
\end{ruledtabular}
\end{table}

\begin{table}[!t]
\caption{Kwant with MUMPS on a GPU. The block column gives the number of rows of
the largest dense block. The times are for one \code{smatrix} call on one core of the A6000 workstation, the
median of five for the devices. The last column estimates the
batch speedup of \kg{} on the H100 over MUMPS~5.9.2 with a GPU.}
\label{tab:mumpsgpu}
\begin{ruledtabular}
\begin{tabular}{lrrrrr}
Device & Block & Kwant & 5.9.2 & 5.9.2, GPU & \kg{} \\
 & (rows) & (ms) & (ms) & (ms) & speedup \\
\colrule
1D wire & 30 & $27.0$ & $25.7$ & $23.3$ & $73{,}630$ \\
RTD & 56 & $22.6$ & $21.6$ & $22.0$ & $6{,}810$ \\
AB ring & 36 & $15.3$ & $15.1$ & $15.6$ & $3{,}490$ \\
Graphene & 60 & $33.5$ & $28.0$ & $28.4$ & $2{,}890$ \\
Hall bar & 118 & $128.7$ & $118.6$ & $121.1$ & $1{,}610$ \\
Rashba & 144 & $83.7$ & $74.5$ & $75.4$ & $1{,}520$ \\
Planar JJ & 164 & $96.4$ & $84.4$ & $87.1$ & $1{,}260$ \\
QPC & 152 & $122.0$ & $106.7$ & $119.7$ & $1{,}270$ \\
3D wire & 300 & $143.1$ & $160.4$ & $138.3$ & $1{,}040$ \\
\end{tabular}
\end{ruledtabular}
\end{table}

\subsection{MUMPS with a GPU}
\label{sec:mumpsgpu}

We built MUMPS~5.9.2 with CUDA and called it from Kwant on the same
matrices as the CPU solver. It can offload dense matrix products and
triangular solves for sufficiently large blocks~\cite{MUMPSguide}.
Table~\ref{tab:mumpsgpu} compares full calls of \code{kwant.smatrix} on one
core of the A6000 workstation.

For all nine devices MUMPS sent nothing to the GPU, because their largest
blocks have only $30$ to $300$ rows. The times with and without the GPU still differ by up to $14\%$ between runs of the same calculation. We multiply the H100 speedup of
Fig.~1(b) by the ratio of the times with the GPU and with stock Kwant. This gives the estimated speedup of
\kg{} over MUMPS with a GPU in the last column. Whether MUMPS uses the GPU depends on the block
size and not on the GPU, so we expect the same on an H100. All results agreed with
stock Kwant to $2\times10^{-11}$.

On the H100 node (Fig.~\ref{fig:mumpsgpu}), MUMPS used complex
double precision, METIS ordering, OpenMP OpenBLAS~0.3.34, and
\code{ICNTL(51)=1} to enable GPU offload. We pinned each process to its
assigned cores. Both programs reused the lead modes, and MUMPS reused
its sparsity analysis. We kept the fastest single-process setting across
up to $16$ cores and tested lower offload thresholds. At the default
threshold MUMPS used the GPU only for cubes of $28^3$ sites or larger.

The graph reduction on the H100 is then $250$ to $1{,}470$ times faster for the
wires, $120$ to $250$ times for the strips (the smallest with \code{chain}, which the figure does not show), and $67$ to $220$ times for the
cubes up to $20^3$ sites. Larger cubes use cuDSS and are $12$ to $22$ times
faster. MUMPS does better when each of the $16$ cores solves its own device. Our
advantage over all $16$ processes together is $20$ to $105$ times for the wires,
$21$ to $34$ times for the strips, $9$ to $21$ times for the cubes up to $20^3$
sites, and $3$ to $4$ times for larger ones.

\newpage
\bibliography{prb_refs}